\documentclass[12pt,a4paper]{amsart}
\pdfoutput=1
\usepackage[T1]{fontenc}
\usepackage{lmodern}
\usepackage[a4paper,margin=22mm,headheight=14pt]{geometry}
\usepackage{amsmath,amssymb,booktabs,graphicx,microtype}
\usepackage{float,etoolbox}
\makeatletter
\patchcmd{\@maketitle}{\global\topskip42\p@}{\global\topskip18\p@}{}{}
\patchcmd{\@maketitle}{\dimen@34\p@}{\dimen@25\p@}{}{}
\makeatother
\usepackage{tikz,pgfplots}
\usetikzlibrary{arrows.meta,positioning,calc}
\pgfplotsset{compat=1.18}
\usepackage[hidelinks,pdfusetitle]{hyperref}
\definecolor{bluepath}{HTML}{126782}
\definecolor{goldpath}{HTML}{B45309}
\definecolor{holdgreen}{HTML}{167A5B}
\definecolor{grayline}{HTML}{717981}
\newcommand{\ket}[1]{\lvert #1\rangle}
\newcommand{\bra}[1]{\langle #1\rvert}
\newcommand{\Rpos}{\mathbb R_{>0}}

\begin{document}
\title[Benedetti's Pump and Aharonov--Bohm Holonomy]{Benedetti's Pump: The Aharonov--Bohm Effect in Renaissance Music}
\author{Pawe\l{} Nurowski}
\address{Center for Theoretical Physics, Polish Academy of Sciences, 02-668 Warsaw, Poland}
\address{Guangdong Technion--Israel Institute of Technology, Shantou, Guangdong 515063, China}
\date{3 December 2026}
\begin{abstract}
The magnetic Aharonov--Bohm effect has a Renaissance musical counterpart. A passage published by Giovanni Battista Benedetti in 1585 determines a synthetic magnetic flux with loop phase $\Theta=2\pi\log_2(81/80)$. We derive this phase from musical tuning, construct the associated $U(1)$ connection, and propose a four-site quantum interferometer to measure it. Different tunings yield different synthetic fluxes, including exact zero-flux controls.
\end{abstract}
\maketitle
\raggedbottom
\allowdisplaybreaks[2]
\vspace{1.8cm}

\section{Aharonov--Bohm flux in Renaissance music}
\begingroup
\setlength{\abovedisplayskip}{7pt}
\setlength{\belowdisplayskip}{7pt}
\setlength{\abovedisplayshortskip}{4pt}
\setlength{\belowdisplayshortskip}{4pt}
In 1959, Aharonov and Bohm showed that the interference of a particle 
of charge $q$ can depend on the magnetic flux $\Phi$ enclosed by its 
paths, even when the magnetic field vanishes along them~\cite{AB}. 
Nearly four centuries earlier, in a work published in 1585, Giovanni 
Battista Benedetti described a musical phenomenon which, as we show 
here, can be interpreted in terms of an effective magnetic flux of 
precisely this kind~\cite{benedetti,capecchiI,capecchiII}.

Consider four sites $b_0,b_1,b_2,b_3$ on an oriented ring, with circuit $\gamma:b_0\to b_1\to b_2\to b_3\to b_0$. The magnetic vector potential $\mathbf A$ contributes a phase $a_{ij}$ to the hopping amplitude along the oriented link from $b_i$ to $b_j$:
\begin{equation}
 a_{ij}=\frac{q}{\hbar}\int_{b_i}^{b_j}\mathbf A\cdot d\boldsymbol{\ell}.
 \label{eq:magnetic-link}
\end{equation}
Adding the four link phases around the ring gives
\begin{equation}
 \Theta=a_{01}+a_{12}+a_{23}+a_{30}
 =\frac{q}{\hbar}\oint_\gamma\mathbf A\cdot d\boldsymbol{\ell}
 =\frac{q\Phi}{\hbar},
 \label{eq:magnetic-loop}
\end{equation}
where $\Phi=\int_S(\nabla\times\mathbf A)\cdot d\mathbf S$ is the oriented magnetic flux through a surface $S$ bounded by $\gamma$. The sum $\Theta$ modulo $2\pi$, unlike the individual phases, is gauge invariant.

Benedetti's passage for three singers, published in 1585, determines the following particular set of link phases (in the gauge specified below):
\begin{equation}
 (a_{01},a_{12},a_{23},a_{30})=
 2\pi\left(\log_2\frac98,0,\log_2\frac9{10},0\right).
 \label{eq:opening-links}
\end{equation}
These are not freely chosen: each is $2\pi\log_2 g_{ij}$, where $g_{ij}$ is the ratio of the upper singer's frequencies after and before the corresponding musical transition. We will derive these ratios below. By Eq.~\eqref{eq:magnetic-loop}, they give the loop phase and effective magnetic flux
\begin{align}
 \Theta&=2\pi\log_2\frac{81}{80}=0.112607\ldots\ \mathrm{rad},\label{eq:opening-phase}\\
 \Phi_{\mathrm{eff}}&=\frac{\hbar}{q}\Theta=\frac{2\pi\hbar}{q}\log_2\frac{81}{80}.
 \label{eq:effective-flux}
\end{align}
For a chosen reference charge $q\ne0$, $\Phi_{\mathrm{eff}}$ is the magnetic flux that would produce the same loop phase in the Aharonov--Bohm setting, modulo $2\pi\hbar/|q|$.

Rather than generating an actual magnetic flux $\Phi_{\mathrm{eff}}$, we propose to implement the hopping phases of Eq.~\eqref{eq:opening-links} directly in the four-site quantum system shown in Fig.~\ref{fig:ring}.

\begin{figure}[H]
\centering
\resizebox{.55\linewidth}{!}{%
\begin{tikzpicture}[x=1cm,y=1cm,>=Stealth,font=\footnotesize]
\coordinate (a) at (-2,0); \coordinate (b) at (0,1.30); \coordinate (c) at (2,0); \coordinate (d) at (0,-1.30);
\draw[bluepath,line width=1.1pt] (a)--(b)--(c);
\draw[goldpath,line width=1.1pt] (c)--(d)--(a);
\foreach \p/\q/\col in {a/b/bluepath,b/c/bluepath,c/d/goldpath,d/a/goldpath}{
 \draw[\col,line width=1.15pt,->] ($(\p)!.34!(\q)$)--($(\p)!.64!(\q)$);
}
\foreach \p in {a,b,c,d}{\fill[black] (\p) circle(1.7pt);}
\node[left=3pt,align=center,font=\scriptsize] at (a) {$b_0$\\Prepare $\ket{0}$};
\node[above=2pt] at (b) {$b_1$};
\node[right=3pt,align=center,font=\scriptsize] at (c) {$b_2$\\Measure $P_2$};
\node[below=2pt] at (d) {$b_3$};
\node[bluepath,align=center,above left=1pt,font=\scriptsize] at ($(a)!.50!(b)$) {$a_{01}=+1.067670$\\$g_{01}=9/8$};
\node[bluepath,align=center,above right=1pt,font=\scriptsize] at ($(b)!.50!(c)$) {$a_{12}=0$\\$g_{12}=1$};
\node[goldpath,align=center,below right=1pt,font=\scriptsize] at ($(c)!.50!(d)$) {$a_{23}=-0.955064$\\$g_{23}=9/10$};
\node[goldpath,align=center,below left=1pt,font=\scriptsize] at ($(d)!.50!(a)$) {$a_{30}=0$\\$g_{30}=1$};
\node[align=center,font=\scriptsize,inner sep=0pt] at (0,0) {Loop phase\\$\Theta=0.112607$ rad\\[2pt]$q\Phi_{\mathrm{eff}}/\hbar=\Theta$};
\end{tikzpicture}%
}
\caption{Benedetti's four-site ring. The musical frequency multipliers $g_{ij}$ determine the oriented link phases $a_{ij}$ (radians) and hence the effective flux. Reverse hops have opposite phases and reciprocal multipliers.}
\label{fig:ring}
\end{figure}
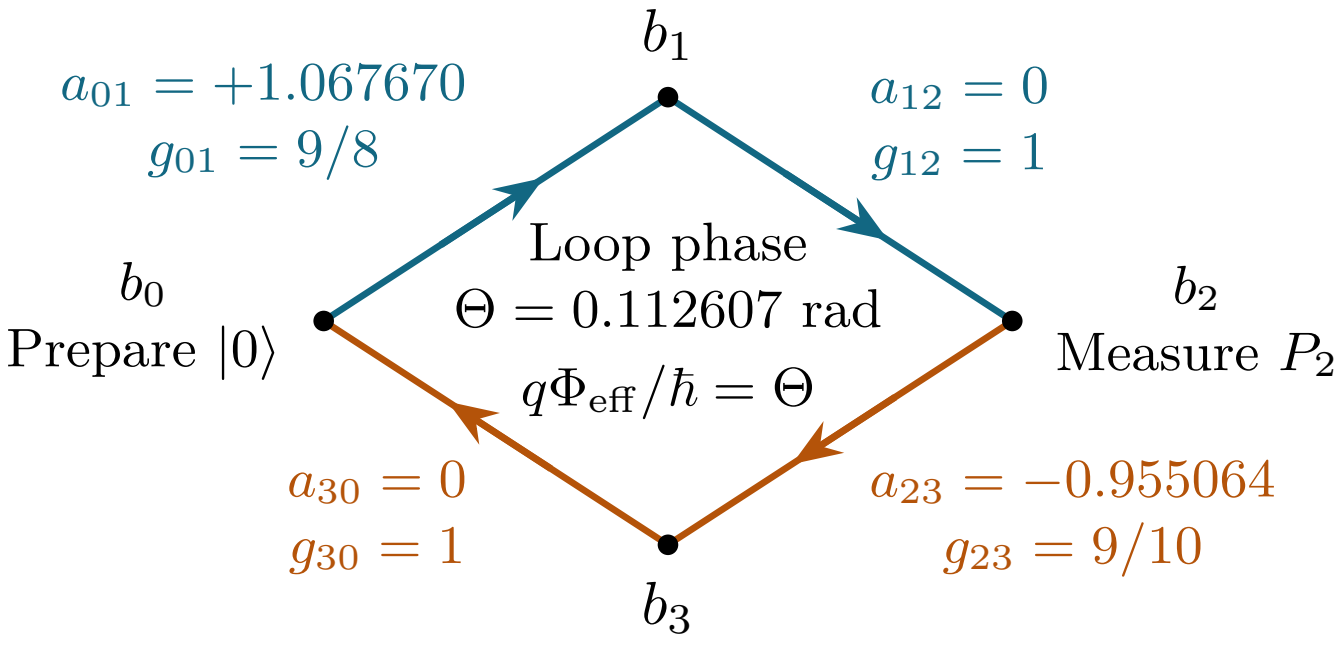

\vspace{0.2cm}
\noindent
Their sum gives the synthetic loop phase $\Theta$. Let $\ket{i}$ denote one excitation at site $b_i$. In a rotating frame with equal site energies, the Hamiltonian is
\begin{equation}
 H(t)=-\sum_{i=0}^3 J_i(t)
 \left(e^{ia_{i,i+1}}\ket{i+1}\bra{i}+\mathrm{h.c.}\right),
 \label{eq:ham}
\end{equation}
where the indices are modulo four and the $J_i(t)$ are real controllable coupling magnitudes.

\noindent Prepare $\ket{0}$, split it coherently between $b_1$ and $b_3$, apply a controllable phase $\beta$ at $b_1$, and recombine the paths at $b_2$. The two pulses specified below give the output population
\begin{equation}
 \boxed{P_2(\beta)=\frac{1+\cos(\beta+\Theta)}2.}
 \label{eq:prob}
\end{equation}
At $\beta=\pi/2$, the predicted population is $0.443816$ rather than the zero-flux value $0.500000$.

\endgroup

\section{Where do these hopping phases come from?}
\begin{figure}[H]
\centering
\resizebox{0.8\linewidth}{!}{%
\begin{tikzpicture}[x=1cm,y=.92cm,font=\small,>=Stealth]
\foreach \x/\lab in {2.30/{I ($b_0$)},5.60/{II ($b_1$)},8.90/{III ($b_2$)},12.20/{IV ($b_3$)},15.50/{I$'$ ($b_0$)}}{
 \node[font=\bfseries] at (\x,3.90) {\lab};
 \draw[grayline!18] (\x,0.10)--(\x,3.52);
}
\foreach \y/\v in {3.05/{Upper (S)},1.80/{Middle (T)},.55/{Lower (B)}}{
 \node[anchor=east,font=\footnotesize] at (1.05,\y) {\v};
}
\foreach \y/\a/\b in {3.05/5.60/8.90,3.05/12.20/15.50,1.80/2.30/5.60,1.80/8.90/12.20,.55/8.90/12.20}{
 \draw[holdgreen,line width=1.45pt] (\a+.86,\y)--(\b-.86,\y);
}
\foreach \y/\a/\b in {3.05/2.30/5.60,3.05/8.90/12.20,1.80/5.60/8.90,1.80/12.20/15.50,.55/2.30/5.60,.55/5.60/8.90,.55/12.20/15.50}{
 \draw[grayline,dashed,->] (\a+.88,\y)--(\b-.88,\y);
}
\foreach \x/\y/\note/\freq in {2.30/3.05/G_4/400,5.60/3.05/A_4/450,8.90/3.05/A_4/450,12.20/3.05/G_4/405,15.50/3.05/G_4/405,
2.30/1.80/D_4/300,5.60/1.80/D_4/300,8.90/1.80/E_4/337.5,12.20/1.80/E_4/337.5,15.50/1.80/D_4/303.75,
2.30/.55/G_3/200,5.60/.55/D_4/300,8.90/.55/C_4/270,12.20/.55/C_4/270,15.50/.55/G_3/202.5}{
 \node[draw=grayline!55,fill=white,rounded corners=1.3pt,minimum width=1.95cm,minimum height=1.02cm,align=center,inner sep=2pt] at (\x,\y) {$\note$\\[1pt] \scriptsize \freq~Hz};
}
\draw[bluepath,line width=.9pt] (1.45,-.08)--(1.45,-.34)--(16.35,-.34)--(16.35,-.08);
\node[bluepath,align=center] at (8.90,-.65) {Same written chord; every frequency multiplied by $81/80$};
\draw[holdgreen,line width=1.45pt] (1.90,-1.18)--(3.15,-1.18);
\node[anchor=west,font=\footnotesize] at (3.35,-1.18) {Frequency held fixed};
\draw[grayline,dashed,->] (9.10,-1.18)--(10.35,-1.18);
\node[anchor=west,font=\footnotesize] at (10.55,-1.18) {Voice changes note};
\end{tikzpicture}%
}
\caption{Benedetti's ascending example~\cite{benedetti,capecchiI,capecchiII}: four combinations of three simultaneous notes, followed by a return to the first. Each row is one singer (S: superius, T: tenor, B: bassus); boxes give written notes and calculated frequencies. Green segments mark held frequencies; dashed arrows mark changed notes. At I$'$ the notes are the same as at I, but every frequency has risen by $1.25\%$.}
\label{fig:voices}
\end{figure}
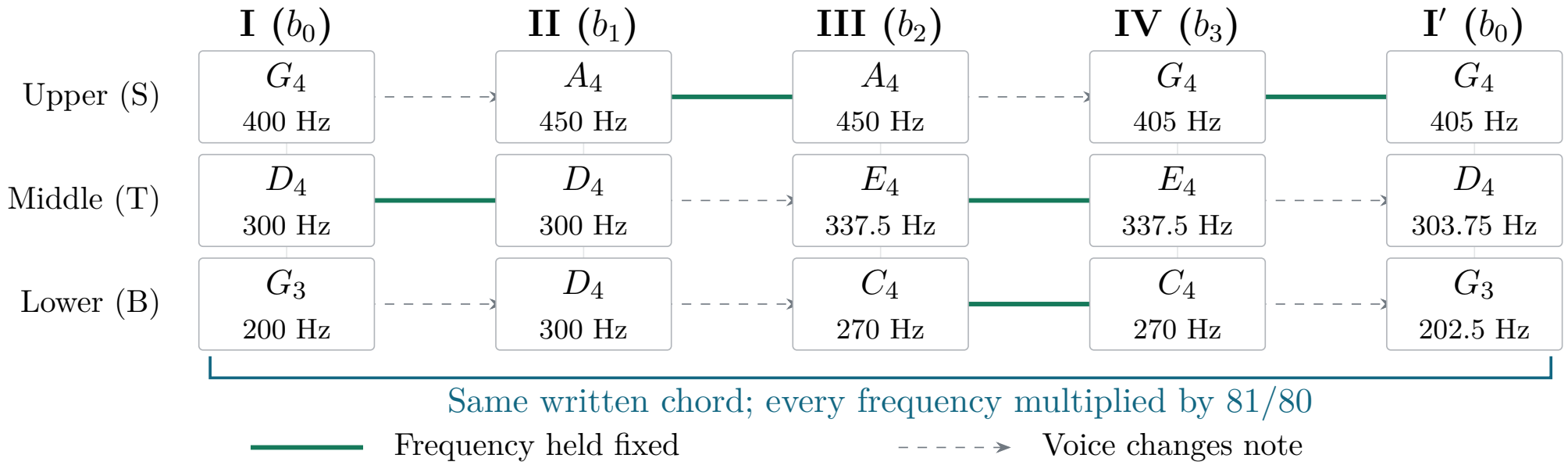

They come from a passage for three singers printed in 1585; the undated letter to Cipriano de Rore cites Zarlino's treatise of 1558. The derivation needs only two musical rules: tune simultaneous notes to prescribed simple frequency ratios, and preserve the frequency of each held note. In Fig.~\ref{fig:voices}, the written notes return, but their frequencies do not.

No knowledge of musical notation is needed. A musical note has a fundamental frequency $f>0$; its written name need not fix that frequency. An interval is the ratio of two frequencies. Notes an octave apart have ratio $2:1$ and share a name; subscripts distinguish registers ($G_4$ is one octave above $G_3$). In \emph{just intonation}, consonant intervals are tuned to simple ratios: the fifth $3:2$, fourth $4:3$, major third $5:4$, minor third $6:5$, and major sixth $5:3$. For example, with ratio $3:2$ the third harmonic of the lower note coincides with the second harmonic of the upper one. Unlike a fixed-pitch keyboard, singers can vary their frequencies to attain these ratios.

\section{Why the pitch changes}
Each column of Fig.~\ref{fig:voices} is a \emph{sonority}: three simultaneously sounding notes. We start with the upper singer at $400$ Hz. The lower singer is an octave below ($200$ Hz) and the middle singer a fourth below ($300$ Hz).

I$\to$II: the middle singer holds $300$ Hz. The upper singer changes from a fourth to a fifth above it, hence rises by $(3/2)/(4/3)=9/8$ to $450$ Hz. The lower singer joins the middle singer at $300$ Hz.

II$\to$III: the upper singer holds $450$ Hz. The middle singer takes a fourth below it ($337.5$ Hz), and the lower singer a major third below the middle ($270$ Hz).

III$\to$IV: the middle and lower singers hold their frequencies. The upper singer changes from a fourth to a minor third above the middle, hence descends by $(6/5)/(4/3)=9/10$ to $405$ Hz.

IV$\to$I$'$: the upper singer holds $405$ Hz, and the other two restore the opening interval ratios. All three are now higher than at the start by
\begin{equation}
 h=\frac{9}{8}\,\frac{9}{10}=\frac{81}{80}.
 \label{eq:comma}
\end{equation}
The written passage closes exactly, whereas the physical frequencies do not. After $w$ forward repetitions, all the starting frequencies are multiplied by $h^w$. This idealized adaptive tuning allows no correction of held notes or compromise of the prescribed intervals, unlike real performances.

The frequency ratio $81/80$ is known in music theory as the \emph{syntonic comma}. Pitch drift in adaptive just intonation is well known~\cite{duffin,stange}; a recent web essay treats musical loops as holonomies on chord graphs~\cite{hansen}. Our next step is to derive the gauge connection of Fig.~\ref{fig:ring} from the two musical rules, rather than to postulate its link phases.

\section{Benedetti's observation}
The above example reveals an incompatibility between three seemingly natural requirements:
\begin{enumerate}
\setlength{\itemsep}{0pt}
\setlength{\parsep}{0pt}
\setlength{\topsep}{3pt}
\item The frequency ratios of simultaneously sounding notes should have their prescribed pure rational values.
\item Whenever a singer holds a note during a transition between two sonorities, its frequency should remain unchanged.
\item Whenever the written music returns to the original sonority, all three frequencies should return to their original values.
\end{enumerate}
Benedetti's example demonstrates that these three requirements cannot be satisfied simultaneously. If the singers respect the first two, the third is necessarily violated: after one complete musical cycle, all three frequencies are multiplied by $81/80$.

Thus, locally consistent tuning rules do not guarantee global consistency of musical pitch. This is precisely the kind of phenomenon that geometry describes in terms of \emph{holonomy}.

\section{The principal bundle}
Let $B$ be the cycle graph with vertices $b_0,b_1,b_2,b_3$ representing I, II, III, IV and edges representing the four transitions. Regard each edge as an interval joining its endpoints, so that the geometric realization of $B$ is a circle. We parametrize this circle by an angle $\theta$ modulo $2\pi$, with $\theta(b_i)=i\pi/2$.

At each vertex write the three frequencies in the order Lower, Middle, Upper as a vector $u_i=s_i p_i$, where $s_i>0$ is the Upper frequency, expressed numerically in Hz, and the dimensionless vector $p_i$ gives the three frequencies relative to it. For example, in sonority I, choosing $s_0=400$ gives $u_0=(200,300,400)$ Hz, while choosing $s_0=440$ gives $u_0=(220,330,440)$ Hz. Both triples have the same internal frequency ratios and realize the same written sonority. The ratios in Fig.~\ref{fig:voices} are
\begin{equation}
\begin{aligned}
 p_0&=(1/2,3/4,1),&p_1&=(2/3,2/3,1),\\
 p_2&=(3/5,3/4,1),&p_3&=(2/3,5/6,1).
\end{aligned}
\label{eq:profiles}
\end{equation}
The set $P_i=\{s_i p_i:s_i>0\}$ of all such tunings is a ray in the space of positive frequency triples. It is the fibre over $b_i$. Above every point of the circle, including the interiors of the edges, we introduce a positive scale $s$. Our total space and its projection are
\begin{equation}
 P=B\times\Rpos,\qquad \pi(\theta,s)=\theta.
 \label{eq:bundle}
\end{equation}
At a vertex $b_i$ the point $(b_i,s_i)$ represents the physical frequency triple $s_i p_i$; at an interior point of an edge, $s$ is an auxiliary coordinate of the geometric model. The same written sonority can have infinitely many physical realizations, all belonging to the same fibre.

\begin{figure}[H]
\centering
\resizebox{.52\linewidth}{!}{%
\begin{tikzpicture}[x=1.15cm,y=.75cm,font=\footnotesize,>=Stealth,scale=1.48,transform shape]
\fill[bluepath!5] (0,.4) rectangle (4.8,3.55);
\draw[grayline!65] (0,.4)--(0,3.55)--(4.8,3.55)--(4.8,.4);
\draw[bluepath,very thick,->] (-.05,.4)--(4.98,.4) node[right] {$\theta$};
\foreach \x/\b/\a in {0/0/0,1.2/1/{\pi/2},2.4/2/{\pi},3.6/3/{3\pi/2},4.8/0/{2\pi}}{
 \draw[bluepath!65] (\x,.4)--(\x,3.55);
 \fill[bluepath] (\x,.4) circle(1.7pt);
 \node[below=2pt,align=center] at (\x,.4) {$b_{\b}$\\[-1pt] $\a$};
}
\draw[holdgreen,dashed,thick] (0,1.05)--(4.8,1.05);
\node[holdgreen,anchor=west,fill=white,inner sep=1pt] at (1.32,1.26) {Reference section $s=1$};
\fill[goldpath] (1.2,2.0) circle(2pt);
\fill[goldpath] (1.2,3.05) circle(2pt);
\draw[goldpath,thick,->] (1.2,2.12)--(1.2,2.94);
\node[goldpath,anchor=east] at (1.1,2.53) {$\lambda$};
\node[anchor=west,fill=white,inner sep=1pt] at (1.35,2.0) {$(b_1,s)$};
\node[anchor=west,fill=white,inner sep=1pt] at (1.35,3.05) {$(b_1,\lambda s)$};
\draw[grayline,dashed,->] (1.2,1.92)--(1.2,.51);
\node[grayline,anchor=east] at (1.1,1.58) {$\pi$};
\node[anchor=west] at (3.64,3.28) {$P$};
\node[anchor=east] at (-.12,3.55) {$s$};
\draw[grayline,->] (-.12,.55)--(-.12,3.42);
\draw[grayline,<->] (0,3.83)--(4.8,3.83);
\node[fill=white,inner sep=1.5pt] at (2.4,3.83) {Identify the two ends};
\node[bluepath,anchor=east] at (-.15,.4) {$B$};
\end{tikzpicture}%
}
\caption{The principal bundle, shown cut open at $b_0$. Identifying the left and right sides gives the cylinder $B\times\Rpos$. Vertical lines are fibres; the projection $\pi$ forgets the scale. The group action (orange) changes the scale within one fibre, not the written sonority. The green line chooses one reference tuning in every fibre. The blue base axis is drawn separately from the allowed positive scales. The vertical spacing is schematic; the action shown has $\lambda>1$.}
\label{fig:bundle}
\end{figure}
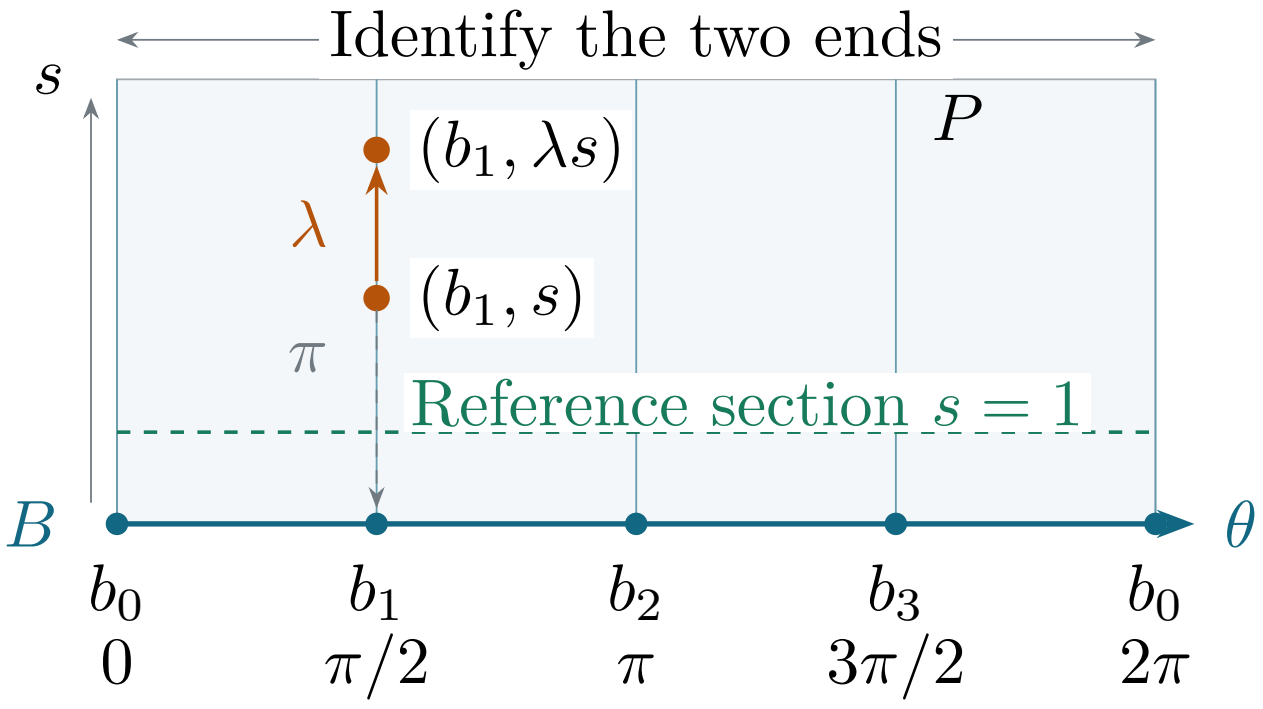

The structure group is $G=\Rpos$ under multiplication. Its right action on $P$ is
\begin{equation}
 (\theta,s)\cdot\lambda=(\theta,\lambda s),
 \qquad \lambda\in G.
 \label{eq:action}
\end{equation}
At the written vertices this multiplies all three frequencies by $\lambda$ and leaves their ratios and the written notes unchanged. The action is free (only $\lambda=1$ fixes a point) and transitive on each fibre (the unique multiplier carrying scale $s$ to $s'$ is $s'/s$). Thus $P\to B$ is a principal $\Rpos$ bundle. Figure~\ref{fig:bundle} shows the two coordinates separately.

The product coordinates in Eq.~\eqref{eq:bundle} define a global reference section $\sigma(\theta)=(\theta,1)$, corresponding at each vertex to the reference tuning $p_i$ with an Upper voice frequency of $1$ Hz. Although the principal bundle is topologically trivial, its connection may have nontrivial holonomy.

\section{The connection from held notes}
Let $p_i^v$ denote the component of the reference frequency triple $p_i$ corresponding to the voice $v\in\{\mathrm{Lower},\mathrm{Middle},\mathrm{Upper}\}$. If voice $v$ holds a note during a transition $b_i\to b_j$, its frequency must remain unchanged. Consequently,
\begin{equation}
\begin{gathered}
 s_i p_i^v=s_j p_j^v,\\
 s_j=g_{ij}s_i,\qquad g_{ij}=\frac{s_j}{s_i}=\frac{p_i^v}{p_j^v}.
\end{gathered}
 \label{eq:transport}
\end{equation}
If only one singer holds a note during a transition, the frequency of that note uniquely determines the new scale $s_j$. If two singers hold their respective notes, however, each of them imposes a condition on $s_j$. These two conditions must be compatible.

This situation occurs in the transition from sonority III to sonority IV, corresponding to the edge $b_2\to b_3$. The Lower voice holds $C_4$, while the Middle voice holds $E_4$.

Using the reference frequency triples given in Eq.~\eqref{eq:profiles}, the requirement that the frequency of the Lower voice remain unchanged gives
\[
 s_2\frac35=s_3\frac23
 \quad\Longrightarrow\quad
 \frac{s_3}{s_2}=\frac{3/5}{2/3}=\frac9{10}.
\]
Independently, the requirement that the frequency of the Middle voice remain unchanged gives
\[
 s_2\frac34=s_3\frac56
 \quad\Longrightarrow\quad
 \frac{s_3}{s_2}=\frac{3/4}{5/6}=\frac9{10}.
\]
Both conditions determine the same new scale $s_3$. Thus, the two singers can simultaneously preserve the frequencies of their notes without violating the prescribed frequency ratios of sonority IV.

The transport along this edge is therefore well defined, with connection coefficient $g_{23}=9/10$.

We can now calculate the connection coefficients for all four transitions (Table~\ref{tab:transport}).
\begin{table}[H]
\caption{The four connection coefficients obtained by preserving the frequencies of the indicated voices.}
\label{tab:transport}
\centering
\setlength{\tabcolsep}{9pt}
\renewcommand{\arraystretch}{1.3}
\begin{tabular}{@{}lll@{}}
\toprule
Transition & Held voice(s) & Coefficient \\
\midrule
I $\to$ II & Middle & $g_{01}=\frac{3/4}{2/3}=\frac98$ \\
II $\to$ III & Upper & $g_{12}=\frac11=1$ \\
III $\to$ IV & Lower and Middle & $g_{23}=\frac9{10}$ \\
IV $\to$ I & Upper & $g_{30}=\frac11=1$ \\
\bottomrule
\end{tabular}
\end{table}

In this way, the musical requirements determine a unique parallel transport along every edge of our four-vertex graph. The corresponding discrete connection is described by the four coefficients
\begin{equation}
 \boxed{(g_{01},g_{12},g_{23},g_{30})=\left(\frac98,1,\frac9{10},1\right).}
 \label{eq:links}
\end{equation}
The transport is the map $T_{ij}(b_i,s_i)=(b_j,g_{ij}s_i)$. It commutes with the group action: rescaling by $\lambda$ before or after transport gives the same result, namely $(b_j,\lambda g_{ij}s_i)$. The reverse of an edge carries $g_{ji}=g_{ij}^{-1}$. These equivariant transports define a discrete principal connection. Its holonomy around the oriented circuit $\gamma$ is the product
\begin{equation}
 h_\gamma=\prod_{i=0}^3 g_{i,i+1}=\frac{81}{80}
 \label{eq:holonomy-real}
\end{equation}
(indices modulo four). The same multiplier is obtained for every positive initial scale.

In new fibre coordinates $s_i'=\lambda_i s_i$, with $\lambda_i>0$ (equivalently, using the reference triple $p_i/\lambda_i$), the transport reads
\begin{equation}
 g_{ij}'=\frac{\lambda_j}{\lambda_i}g_{ij}.
 \label{eq:gauge-real}
\end{equation}
The factors $\lambda_i$ cancel in the product around the loop, so $h_\gamma$ is independent of the chosen reference tunings. For example, choose new reference scales $1,9/8,9/8,81/80$ at the four vertices. In these coordinates the first three transport coefficients become $1$, and the closing coefficient is $81/80$. This is a gauge choice, not a change of the singers' rules.

The nonidentity holonomy in Eq.~\eqref{eq:holonomy-real} is exactly the obstruction identified above: no fixed set of three frequencies at each written sonority can be preserved by all four transports.

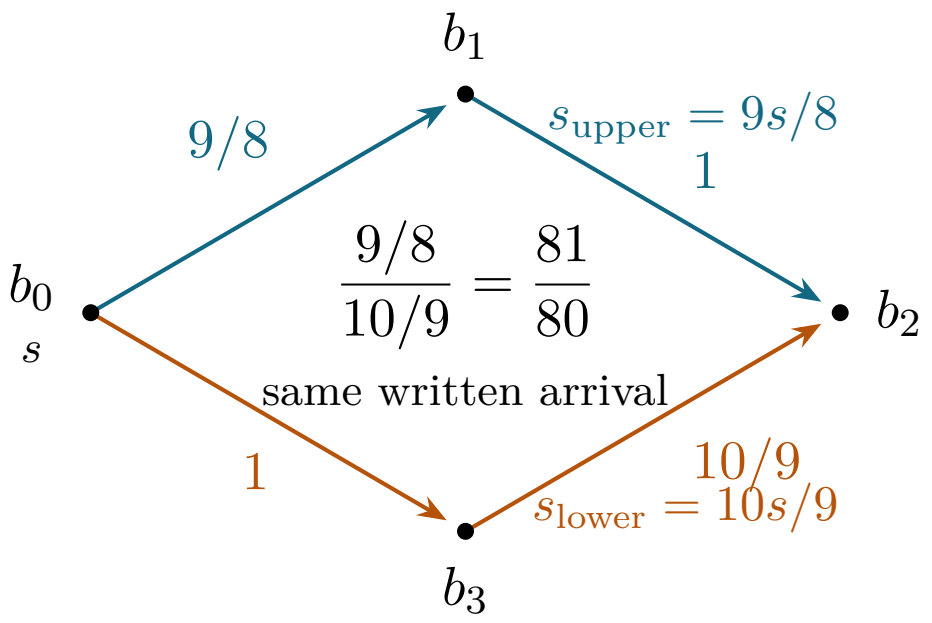
\begin{figure}[H]
\centering
\resizebox{.38\linewidth}{!}{%
\begin{tikzpicture}[font=\small,>=Stealth,x=.88cm,y=.88cm,scale=1.45,transform shape]
\coordinate (a) at (-3,0);\coordinate (b) at (0,1.75);\coordinate (c) at (3,0);\coordinate (d) at (0,-1.75);
\draw[bluepath,line width=1.2pt,->] (a)--($(b)!.05!(a)$);
\draw[bluepath,line width=1.2pt,->] (b)--($(c)!.05!(b)$);
\draw[goldpath,line width=1.2pt,->] (a)--($(d)!.05!(a)$);
\draw[goldpath,line width=1.2pt,->] (d)--($(c)!.05!(d)$);
\foreach \p/\n in {a/0,b/1,c/2,d/3}{\fill[black] (\p) circle(1.7pt);}
\node[left=3pt,align=center] at (a) {$b_0$\\[-1pt] \scriptsize $s$};
\node[above=3pt] at (b) {$b_1$};
\node[right=3pt,align=center] at (c) {$b_2$};
\node[below=3pt] at (d) {$b_3$};
\node[above left=1pt,bluepath] at ($(a)!.54!(b)$) {$9/8$};
\node[above right=1pt,bluepath] at ($(b)!.54!(c)$) {$1$};
\node[below left=1pt,goldpath] at ($(a)!.54!(d)$) {$1$};
\node[below right=1pt,goldpath] at ($(d)!.54!(c)$) {$10/9$};
\node[align=center] at (0,0) {$\displaystyle\frac{9/8}{10/9}=\frac{81}{80}$\\[4pt] \scriptsize same written arrival};
\node[bluepath,anchor=east,font=\footnotesize] at (3.15,1.56) {$s_{\rm upper}=9s/8$};
\node[goldpath,anchor=east,font=\footnotesize] at (3.15,-1.56) {$s_{\rm lower}=10s/9$};
\end{tikzpicture}%
}
\caption{Two paths from I to III. The upper route follows I$\to$II$\to$III; the lower follows I$\to$IV$\to$III, reversing two edges of the original cycle. The latter uses $g_{32}=10/9$. The same written sonority at $b_2$ has two different physical realizations, whose frequencies differ by the factor $81/80$. The comparison is independent of the starting scale $s$.}
\label{fig:routes}
\end{figure}

In fact, one need not perform a full circuit to observe the mismatch. Take the two routes from $b_0$ to $b_2$ in Fig.~\ref{fig:routes}. They yield upper frequencies $9s_0/8$ and $10s_0/9$, respectively. Their ratio is $81/80$. Thus the frequency ratio $81/80$ measures the failure of transport along the two paths to agree. On the cycle graph, contractible loops reduce to the constant loop by cancelling forward and backward traversals. The edge rule can also be realized by $s(t)=s_i g_{ij}^{\eta(t)}$, where $\eta$ smoothly increases from $0$ to $1$ and is constant near the endpoints. This interpolates the connection, not the sung frequencies. Its curvature vanishes on the one-dimensional base, yet the monodromy is $w\mapsto h^w$ for winding number $w\in\mathbb Z$. The interior of the ring is not part of the base.

\section{From frequency rescalings to phase rotations}
The musical equivalence of notes separated by an octave provides us with a natural group homomorphism from $\Rpos$, the structure group of Benedetti's principal bundle, to $U(1)$, the structure group familiar from the geometrical description of the Aharonov--Bohm effect. This will enable us to reformulate Benedetti's musical transport and its holonomy in the language of a principal $U(1)$ bundle.

To construct this homomorphism, recall that pitches separated by an integer number of octaves belong to the same pitch class. We represent a frequency $f$ by a point on the unit circle,
\begin{equation}
 z(f)=\exp\!\left(2\pi i\log_2\frac{f}{f_*}\right),
 \label{eq:pitch}
\end{equation}
where $f_*$ is an arbitrary positive reference frequency. This angle is a coordinate for pitch class, \emph{not} the temporal phase of an acoustic wave.

Let us examine what happens to this point when the frequency $f$ is multiplied by a positive number $r$. We have
\begin{equation}
\begin{aligned}
 z(rf)&=\exp\!\left(2\pi i\log_2\frac{rf}{f_*}\right)\\
 &=\exp(2\pi i\log_2r)\,z(f).
\end{aligned}
\label{eq:rescale-phase}
\end{equation}
Thus, every frequency rescaling by $r$ becomes a rotation of the unit circle through the angle $2\pi\log_2r$.

This observation leads naturally to the map
\begin{equation}
\begin{aligned}
 \chi:\Rpos&\longrightarrow U(1),\\
 r&\longmapsto\exp(2\pi i\log_2r).
\end{aligned}
\label{eq:homomorphism}
\end{equation}
It is a group homomorphism because
\begin{equation}
 \chi(r_1r_2)=\chi(r_1)\chi(r_2).
 \label{eq:chi-product}
\end{equation}
Every rotation of the circle can be obtained in this way: for a rotation through an angle $\alpha$, take $r=2^{\alpha/(2\pi)}$. However, different frequency rescalings can produce the same rotation. In particular, multiplying a frequency by 2, 4, or any other integer power of 2 leaves the corresponding point on the circle unchanged.
Indeed,
\begin{equation}
 \chi(r)=1\quad\Longleftrightarrow\quad r=2^k,\qquad k\in\mathbb Z.
 \label{eq:kernel}
\end{equation}
The kernel of our homomorphism is therefore the subgroup
\[
 2^{\mathbb Z}=\left\{\ldots,\tfrac14,\tfrac12,1,2,4,\ldots\right\},
\]
consisting precisely of the frequency rescalings corresponding to integer numbers of octaves.

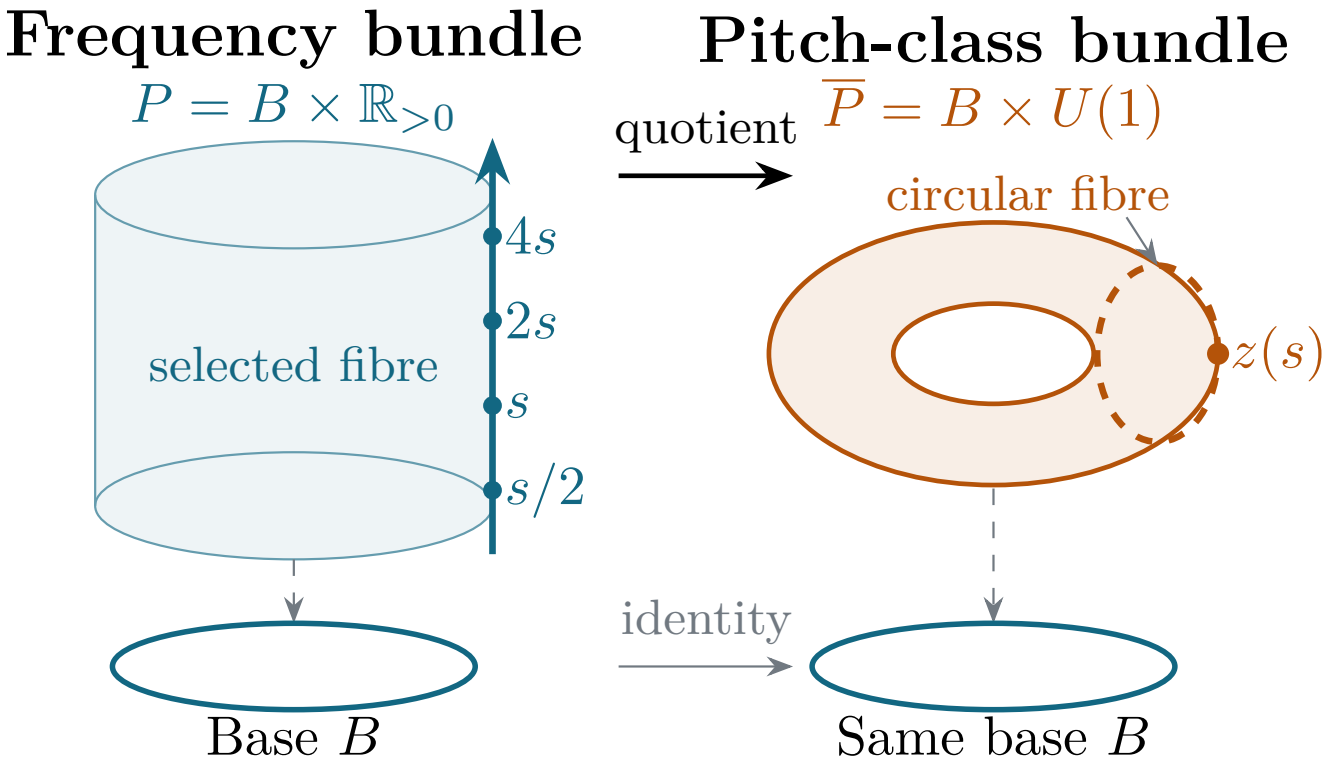
\begin{figure}[H]
\centering
\resizebox{.54\linewidth}{!}{%
\begin{tikzpicture}[x=1.1cm,y=1.1cm,>=Stealth,font=\footnotesize]
\node[font=\bfseries] at (-2.0,3.55) {Frequency bundle};
\node[bluepath] at (-2.0,3.15) {$P=B\times\Rpos$};
\fill[bluepath!7] (-3.15,.85) -- (-3.15,2.65) arc[start angle=180,end angle=0,x radius=1.15,y radius=.31] -- (-.85,.85) arc[start angle=0,end angle=-180,x radius=1.15,y radius=.31] --cycle;
\draw[bluepath!65] (-3.15,.85)--(-3.15,2.65) (-.85,.85)--(-.85,2.65);
\draw[bluepath!65] (-2.0,2.65) ellipse (1.15 and .31);
\draw[bluepath!65] (-2.0,.85) ellipse (1.15 and .31);
\draw[bluepath,line width=1.2pt,->] (-.85,.57)--(-.85,2.98);
\foreach \yy/\lab in {.94/{s/2},1.43/{s},1.92/{2s},2.41/{4s}}{
 \fill[bluepath] (-.85,\yy) circle(1.7pt);
 \node[bluepath,anchor=west,inner sep=2pt] at (-.85,\yy) {$\lab$};
}
\node[font=\scriptsize,bluepath] at (-2.0,1.67) {selected fibre};
\node[font=\bfseries] at (2.05,3.55) {Pitch-class bundle};
\node[goldpath] at (2.05,3.15) {$\overline P=B\times U(1)$};
\path[fill=goldpath!10,even odd rule] (2.05,1.73) ellipse (1.3 and .76) (2.05,1.73) ellipse (.58 and .29);
\draw[goldpath,line width=.85pt] (2.05,1.73) ellipse (1.3 and .76);
\draw[goldpath,line width=.85pt] (2.05,1.73) ellipse (.58 and .29);
\draw[goldpath,line width=1.2pt,dashed] (3.0,1.73) ellipse (.35 and .51);
\fill[goldpath] (3.35,1.73) circle(2pt);
\node[goldpath,anchor=west,inner sep=2pt] at (3.35,1.73) {$z(s)$};
\node[font=\scriptsize,goldpath] at (2.25,2.66) {circular fibre};
\draw[->,grayline] (2.82,2.52)--(3.0,2.24);
\draw[->,grayline,dashed] (-2.0,.54)--(-2.0,.17);
\draw[->,grayline,dashed] (2.05,.95)--(2.05,.17);
\draw[bluepath,line width=1pt] (-2.0,-.08) ellipse (1.05 and .25);
\draw[bluepath,line width=1pt] (2.05,-.08) ellipse (1.05 and .25);
\node at (-2.0,-.48) {Base $B$};
\node at (2.05,-.48) {Same base $B$};
\draw[->,line width=.85pt] (-.12,2.76)--(.89,2.76);
\node[above,font=\scriptsize] at (.39,2.76) {quotient};
\draw[->,grayline] (-.12,-.08)--(.89,-.08);
\node[above,font=\scriptsize,grayline] at (.39,-.08) {identity};
\end{tikzpicture}%
}
\caption{Passing from the original principal bundle with positive real fibres to a principal bundle with circular fibres. The base space is unchanged. The four marked points on the selected real fibre ($s/2,s,2s,4s$) are identified with the single point $z(s)$ of the corresponding circular fibre. Both total spaces are shown schematically.}
\label{fig:bundle-quotient}
\end{figure}

In mathematical language, identifying such rescalings amounts to passing to the quotient group
\begin{equation}
 \boxed{\Rpos/2^{\mathbb Z}\simeq U(1).}
 \label{eq:quotient}
\end{equation}
We can now perform this identification in every fibre of Benedetti's principal bundle. The base space $B$ remains unchanged, but each fibre, previously parametrized by a positive real number $s$, becomes a circle parametrized by $z(s)$ (Fig.~\ref{fig:bundle-quotient}).

The resulting principal bundle is
\begin{equation}
 \boxed{\overline P=P/2^{\mathbb Z}\simeq B\times U(1).}
 \label{eq:quotient-bundle}
\end{equation}
The original musical connection induces a connection on this new bundle. Recall that parallel transport along the edge $b_i\to b_j$ was described by $s_j=g_{ij}s_i$ [Eq.~\eqref{eq:transport}]. Applying our homomorphism to the rescaling, we obtain
\[
 z(s_j)=\chi(g_{ij})z(s_i).
\]
Introducing the notation
\begin{equation}
\begin{aligned}
 U_{ij}&=\chi(g_{ij})=e^{ia_{ij}},\\
 a_{ij}&=2\pi\log_2g_{ij},\qquad z(s_j)=U_{ij}z(s_i),
\end{aligned}
 \label{eq:phase}
\end{equation}
we have thus obtained a principal $U(1)$ bundle equipped with a discrete connection of precisely the type used in lattice descriptions of the Aharonov--Bohm effect.

Since $\chi$ is a group homomorphism, the holonomy of the new connection is simply the image of the original musical holonomy:
\begin{equation}
\begin{aligned}
 W_\gamma&=\prod_{i=0}^3 U_{i,i+1}=\chi\!\left(\prod_{i=0}^3 g_{i,i+1}\right)=\chi(h_\gamma).
\end{aligned}
\label{eq:induced-holonomy}
\end{equation}
Consequently,
\begin{equation}
\begin{split}
 \boxed{W_\gamma=\exp\!\left(2\pi i\log_2\frac{81}{80}\right)=e^{i\Theta}},\\
 \Theta=2\pi\log_2(81/80)=0.112606669\ldots .
\end{split}
\label{eq:wilson}
\end{equation}
This is the Wilson loop with the phase announced in Eq.~\eqref{eq:opening-phase}: the phases in Eq.~\eqref{eq:opening-links} have now been derived from the score and the tuning rules. A change of the phase origin at each site by $\alpha_i$ changes $U_{ij}$ to $e^{i\alpha_j}U_{ij}e^{-i\alpha_i}$. These extra factors cancel in the product around the loop, leaving $W_\gamma$ unchanged.

\begin{figure}[H]
\centering
\resizebox{.42\linewidth}{!}{%
\begin{tikzpicture}[font=\small,>=Stealth,x=.9cm,y=.9cm,scale=1.45,transform shape]
\coordinate (O) at (0,0);\def\rr{2.14}
\draw[grayline!60,line width=.6pt] (O) circle(\rr);
\draw[grayline!45] (-2.45,0)--(2.48,0) (0,-2.36)--(0,2.4);
\foreach \a in {90,180,270}{\draw[grayline] (\a:2.08)--(\a:2.20);}
\draw[bluepath,line width=1.35pt,->] (0:\rr) arc[start angle=0,end angle=61.173,radius=\rr cm];
\draw[goldpath,line width=1.35pt,->] (61.173:1.88) arc[start angle=61.173,end angle=6.45189,radius=1.88cm];
\draw[grayline,dashed] (61.173:1.88)--(61.173:\rr) (6.45189:1.88)--(6.45189:\rr);
\fill[black] (0:\rr) circle(1.8pt);
\fill[goldpath] (6.45189:\rr) circle(2.0pt);
\fill[bluepath] (61.173:\rr) circle(2.0pt);
\draw[holdgreen,->,line width=1.5pt] (0:2.37) arc[start angle=0,end angle=6.45189,radius=2.37cm];
\node[bluepath,align=center] at (0.32,2.75) {Peak $450$ Hz\\\scriptsize $+61.173^\circ$};
\draw[bluepath] (61.173:\rr) -- (.78,2.29);
\node[goldpath,anchor=west,align=left,font=\footnotesize] at (2.47,.76) {Return\\$405$ Hz};
\draw[goldpath] (6.45189:\rr)--(2.4,.72);
\node[anchor=west,font=\footnotesize] at (2.47,-.15) {Start $400$ Hz};
\node[holdgreen,align=center,font=\footnotesize] at (0,-.76) {Net rotation\\$\Theta=6.452^\circ$};
\node[goldpath,font=\footnotesize] at (.6,.88) {$-54.721^\circ$};
\node[font=\footnotesize,grayline] at (0,-2.64) {Octave circle ($2\pi$ per octave)};
\end{tikzpicture}%
}
\caption{Pitch modulo octaves, with $f_*=400$ Hz. The upper voice moves from $400$ to $450$ Hz (blue arc), then from $450$ to $405$ Hz (orange arc, drawn on an inner radius for clarity). The other transitions leave its frequency unchanged. The net angle (green) is the musical Wilson-loop phase.}
\label{fig:circle}
\end{figure}
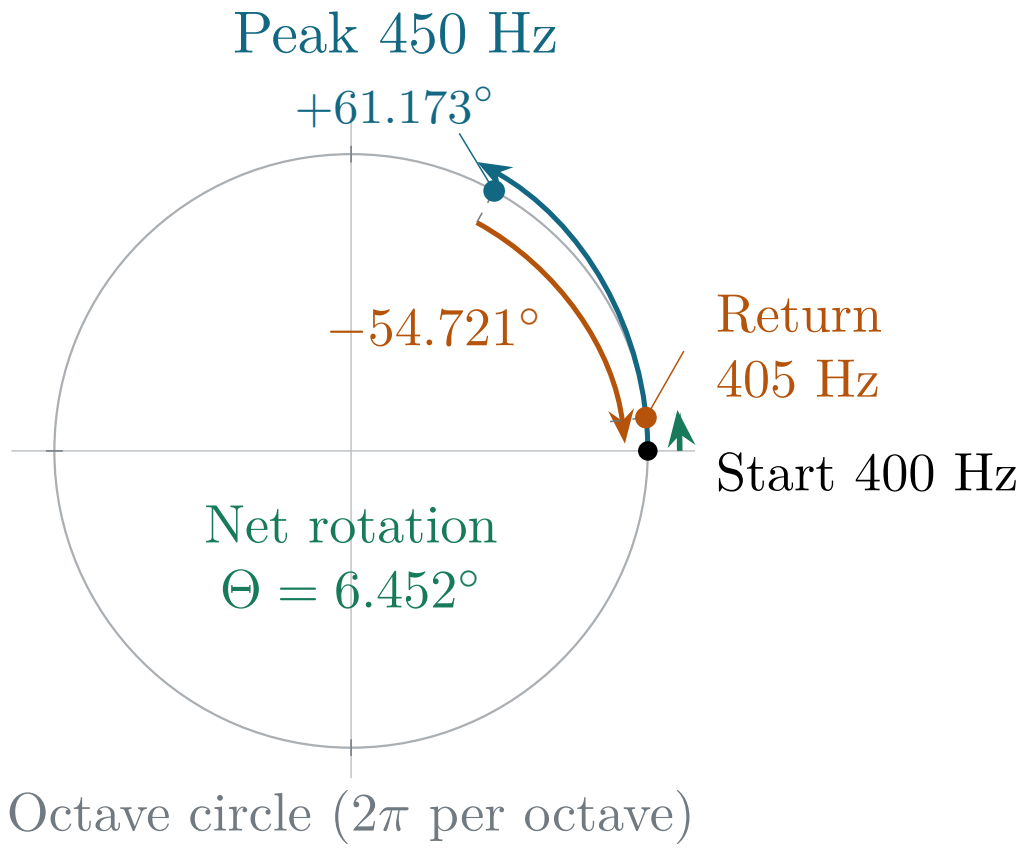

The phase is about $6.452^\circ$. Figure~\ref{fig:circle} depicts this operation. The two paths of Fig.~\ref{fig:routes} acquire phases $2\pi\log_2(9/8)$ and $2\pi\log_2(10/9)$; their difference is precisely $\Theta$. This identifies the musical transport with a $U(1)$ lattice gauge connection on a ring. In the magnetic Aharonov--Bohm problem, the corresponding holonomy is $\exp(iq\Phi/\hbar)$, as in Eq.~\eqref{eq:magnetic-loop}~\cite{AB}. The musical phases therefore realize the effective flux in Eq.~\eqref{eq:effective-flux}. The musical connection is likewise flat with nontrivial holonomy. Unlike the quantum phenomenon, the original musical process involves classical frequencies; the equivalence concerns the connection after taking the octave quotient, not its microscopic dynamics.

\section{Quantum readout of the musical holonomy}
We now return to the Hamiltonian~\eqref{eq:ham}. The derived $U(1)$ connection provides its Peierls phases. Complex hopping amplitudes can be engineered, for example, by modulating couplings between superconducting qubits~\cite{roushan}. We propose the following idealized two-pulse protocol, rather than report an experimental implementation. It measures the loop phase without requiring a particle to complete a full circuit.

Prepare $\ket{0}$. In the first pulse switch on just the links $01$ and $30$, with equal magnitude $J>0$. The initial state couples to the normalized bright state $(e^{ia_{01}}\ket{1}+e^{-ia_{30}}\ket{3})/\sqrt{2}$ with magnitude $\sqrt{2}J$. A pulse of duration $\tau=\pi\hbar/(2\sqrt{2}J)$ transfers the excitation completely into that superposition, up to a common factor $i$. Apply a controllable phase $\beta$ to $\ket{1}$. In the second pulse switch on only $12$ and $23$, again with magnitude $J$ and duration $\tau$. The component of the intermediate state in the second bright state is transferred to $\ket{2}$; the orthogonal dark component stays on the intermediate sites. The output amplitude is
\begin{equation}
 \bra{2}\psi_{\rm out}\rangle=-\tfrac12\left[
 e^{i(a_{01}+a_{12}+\beta)}+e^{-i(a_{30}+a_{23})}\right].
 \label{eq:amp}
\end{equation}
Taking the squared modulus of Eq.~\eqref{eq:amp} gives Eq.~\eqref{eq:prob}, the detection probability at $b_2$.
\begin{figure}[H]
\centering
\resizebox{.52\linewidth}{!}{%
\begin{tikzpicture}[font=\footnotesize,>=Stealth,x=1cm,y=1cm,scale=1.4,transform shape]
\node[anchor=west,font=\bfseries] at (-1.35,3.15) {(a) Split, phase, recombine};
\foreach \shift/\which/\ttl in {0/1/{Pulse 1},4.18/2/{Pulse 2}}{
\begin{scope}[xshift=\shift cm,yshift=1.48cm]
\coordinate (A) at (-.93,0);\coordinate (B) at (0,.87);\coordinate (C) at (.93,0);\coordinate (D) at (0,-.87);
\draw[grayline!40,dashed] (A)--(B)--(C)--(D)--cycle;
\ifnum\which=1
 \draw[bluepath,line width=1.3pt,->] (A)--($(B)!.10!(A)$);
 \draw[goldpath,line width=1.3pt,->] (A)--($(D)!.10!(A)$);
 \node[bluepath,above left,font=\scriptsize] at ($(A)!.47!(B)$) {$a_{01}$};
 \node[goldpath,below left,font=\scriptsize] at ($(A)!.47!(D)$) {$-a_{30}$};
\else
 \draw[bluepath,line width=1.3pt,->] (B)--($(C)!.10!(B)$);
 \draw[goldpath,line width=1.3pt,->] (D)--($(C)!.10!(D)$);
 \node[bluepath,above right,font=\scriptsize] at ($(B)!.47!(C)$) {$a_{12}$};
 \node[goldpath,below right,font=\scriptsize] at ($(D)!.47!(C)$) {$-a_{23}$};
\fi
\foreach \p/\n/\loc in {A/0/left,B/1/above,C/2/right,D/3/below}{\fill[black] (\p) circle (1.7pt) node[\loc=1.5pt] {$b_{\n}$};}
\node[font=\bfseries] at (0,-1.48) {\ttl};
\end{scope}
}
\node[align=center,holdgreen,font=\scriptsize] at (2.09,2.14) {Apply phase\\$e^{i\beta}$ at $b_1$};
\draw[->,holdgreen] (1.5,1.48)--(2.68,1.48);
\node[align=center,font=\scriptsize] at (0,-.73) {Prepare $\ket{0}$\\ $\tau=\pi\hbar/(2\sqrt2J)$};
\node[align=center,font=\scriptsize] at (4.18,-.73) {Measure $P_2$\\ same duration $\tau$};
\end{tikzpicture}%
}

\par\smallskip
\resizebox{.86\linewidth}{!}{%
\begin{tikzpicture}[font=\footnotesize]
\begin{axis}[width=.86\linewidth,height=6.0cm,
 title={(b) Predicted interference fringe},title style={font=\footnotesize\bfseries,at={(0,1.03)},anchor=south west},
 xlabel={Reference phase $\beta$},ylabel={$P_2$},xmin=0,xmax=360,ymin=0,ymax=1,
 xtick={0,90,180,270,360},xticklabels={$0$,$\pi/2$,$\pi$,$3\pi/2$,$2\pi$},
 ytick={0,.25,.5,.75,1},grid=major,grid style={grayline!15},
 tick label style={font=\small},label style={font=\small},
 legend style={at={(.5,.96)},anchor=north,draw=none,fill=white,font=\small,legend columns=2},
 samples=181,domain=0:360]
\addplot[grayline,dashed,line width=.9pt] {(1+cos(x))/2};\addlegendentry{Zero flux}
\addplot[bluepath,line width=1.2pt] {(1+cos(x+6.4518867))/2};\addlegendentry{Benedetti}
\draw[grayline,dotted] (axis cs:90,0)--(axis cs:90,1);
\addplot[only marks,mark=*,mark size=1.9pt,bluepath,forget plot] coordinates {(90,.44381558)};
\addplot[only marks,mark=o,mark size=1.8pt,grayline,forget plot] coordinates {(90,.5)};
\node[font=\scriptsize,bluepath,anchor=west,fill=white,inner sep=1.3pt] at (axis cs:105,.47) {$0.4438$};
\end{axis}
\end{tikzpicture}%
}
\caption{Proposed quantum readout. (a) The first pulse splits one excitation at $b_0$ between $b_1$ and $b_3$. After a controlled phase shift at $b_1$, the second pulse recombines the paths at $b_2$. Solid arrows indicate active couplings and dashed lines inactive couplings. (b) Ideal population of $b_2$ as the reference phase $\beta$ is scanned. The musical tuning displaces the fringe relative to the zero-flux control by the phase in Eq.~\eqref{eq:wilson}. These are analytic predictions, not experimental data.}
\label{fig:readout}
\end{figure}
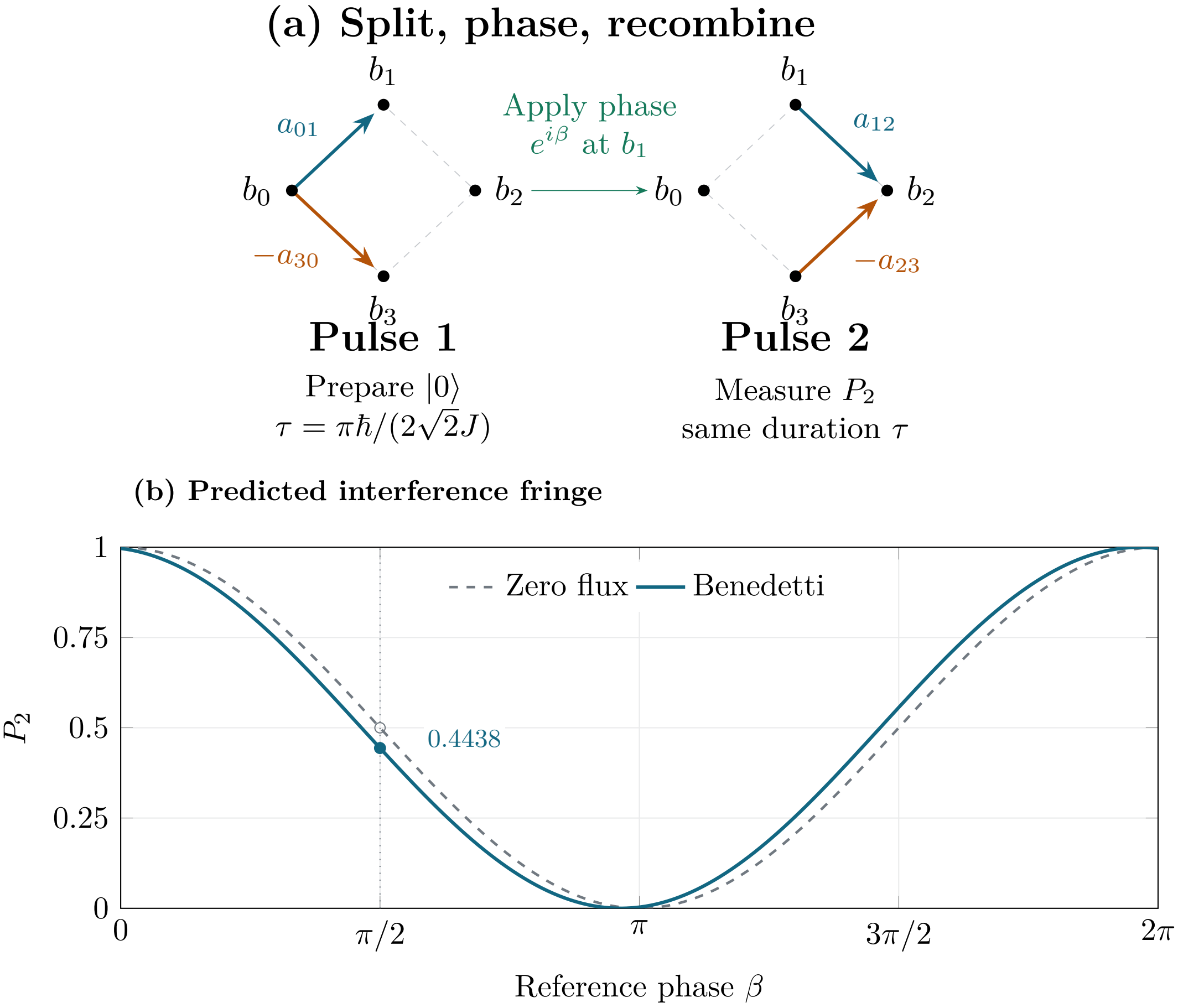

The interference compares precisely the two musical routes of Fig.~\ref{fig:routes}. At $\beta=\pi/2$, reversing all link phases changes the population from $0.443816$ to $0.556184$; their difference is $\sin\Theta$. This signed test is linear in the small phase, unlike the quadratic signal at $\beta=0$. In an experiment, scan $\beta$, calibrate pulse areas and relative dynamical phases with a zero-flux control, and fit the fringe shift (Fig.~\ref{fig:readout}). Imperfect coherence and couplings can reduce visibility; the quoted predictions assume ideal unitary evolution.

\section{Changing the tuning changes the flux}
The same construction can use other musical tuning rules. This supplies a non-arbitrary control with vanishing loop phase. In $n$-tone equal temperament ($n$-TET), an octave is divided into $n$ equal steps, each multiplying the frequency by $2^{1/n}$. Here we retain the held-note rule, not a fixed map from written notes to keyboard keys (the latter would eliminate pitch drift by definition). We approximate the ratios in Eq.~\eqref{eq:profiles} by the nearest powers of $2^{1/n}$, rounding in logarithmic frequency. Define the step counts of the nearest fifth and minor third by
\begin{equation}
 F_n=\operatorname{round}\!\left(n\log_2\frac32\right),\quad
 Q_n=\operatorname{round}\!\left(n\log_2\frac65\right).
 \label{eq:round}
\end{equation}
The pure reference triples expressed as rounded step offsets relative to the upper note become $(-n,F_n-n,0)$, $(-F_n,-F_n,0)$, $(Q_n-n,F_n-n,0)$ and $(-F_n,-Q_n,0)$. These are obtained by rounding the ratios to the upper voice; in particular the major sixth is the octave complement of the minor third. Both held voices on III$\to$IV still give the same transport. Using Eq.~\eqref{eq:transport}, the four step changes are $2F_n-n$, $0$, $F_n+Q_n-n$, $0$. Thus the net step change and phase are
\begin{equation}
 k_n=3F_n+Q_n-2n,\qquad \Theta_n=\frac{2\pi k_n}{n}
 \pmod{2\pi}.
 \label{eq:tet}
\end{equation}
The absolute-frequency multiplier is $2^{k_n/n}$. A second possible prescription preserves the relation between the two thirds and the fifth by first rounding the major third $M_n=\operatorname{round}(n\log_2(5/4))$, then putting $Q_n=F_n-M_n$; in that case $k_n=4F_n-M_n-2n$. The distinction is important because independent rounding of intervals need not preserve all their additive relations.

\begin{table}[H]
\caption{Predicted phase and output population for the nearest-reference-note prescription of Eq.~\eqref{eq:tet}. All phases shown use the signed representative indicated by the step drift. The final row is exact just intonation.}
\label{tab:controls}
\centering
\begin{tabular}{@{}lrrr@{}}
\toprule
Tuning & $k_n$ & $\Theta_n$ (rad) & $P_2(\pi/2)$\\
\midrule
11-TET & $-1$ & $-0.571199$ & $0.770320$\\
12-TET & $0$ & $0$ & $0.500000$\\
19-TET & $0$ & $0$ & $0.500000$\\
31-TET & $0$ & $0$ & $0.500000$\\
53-TET & $1$ & $0.118551$ & $0.440863$\\
Just intonation & --- & $0.112607$ & $0.443816$\\
\bottomrule
\end{tabular}
\end{table}

Table~\ref{tab:controls} gives three kinds of control: the 12-, 19- and 31-TET approximations eliminate the pitch drift exactly in either prescription; 11-TET reverses the sign of the drift; and 53-TET retains a phase close to the untempered one. In either prescription the unwrapped phase converges to $\Theta$ as $n\to\infty$. Indeed each rounding contributes at most half a step, so the first prescription satisfies
\begin{equation}
 \left|\frac{2\pi k_n}{n}-\Theta\right|\leq \frac{4\pi}{n},
 \label{eq:bound}
\end{equation}
with $5\pi/n$ in the second. These bounds imply that absolute-frequency closure is possible for only finitely many $n$: enumerating the integers below the respective cutoffs $112$ and $140$ yields 30 and 28 zero-drift temperaments, respectively (including the degenerate small grids). The largest are $n=100$ and $129$. Closure of absolute frequency ($k_n=0$) must be distinguished from closure modulo octaves ($k_n\equiv0\pmod n$). The quantum measurement tests the latter, as it is sensitive only to $W_\gamma$. Regular meantone tunings also give zero drift: writing the tempered fifth as $F$ and the major third as $M$, the loop multiplier is $F^4/(4M)$, which equals one when $M=F^4/4$. The quarter-comma and third-comma meantone tunings satisfy this relation.

\section{Discussion}
The four phases of the quantum ring are not fitted parameters: they follow from a sixteenth-century musical example and the identification of pitches separated by octaves. The classical frequency multiplier $81/80$ becomes a $U(1)$ Wilson loop, and the quantum interference experiment provides an operational readout of that loop. Changing the tuning changes the phase; it can eliminate or even reverse the signal. This is not a new microscopic mechanism for the Aharonov--Bohm effect, nor a quantum phase acquired by the original sound wave. It provides an exact mathematical realization of the same flat-connection holonomy in a different physical setting. The construction extends to other cycles of mutually compatible sonorities, with one synthetic Wilson loop for each independent cycle. Thus a historical problem of tuning supplies a family of controllable synthetic fluxes and corresponding interference predictions.

\section*{Acknowledgments}
I thank Jan Gutt for suggesting that I write this paper.

\vspace{1cm}
\paragraph*{\emph{Data availability.}} This work presents an analytic model and predictions. No experimental data were generated. The equations specify all numerical values and plotted curves.
\paragraph*{\emph{AI use disclosure.}} ChatGPT (OpenAI, GPT-6.2) was used as a tool in the preparation of this article, including checking calculations, searching the literature, and preparing figures, under the author's direction.

\end{document}